\documentclass[journal,twoside,web]{ieeecolor}
\usepackage{jsen}
\usepackage{etoolbox}
\usepackage{color,soul}
\usepackage{cite}
\usepackage{amsmath,amssymb,amsfonts}
\usepackage{algorithmic}
\usepackage{graphicx}
\usepackage{textcomp}
\usepackage{wrapfig}
\usepackage[final]{changes}

\def\BibTeX{{\rm B\kern-.05em{\sc i\kern-.025em b}\kern-.08em
    T\kern-.1667em\lower.7ex\hbox{E}\kern-.125emX}}
\definecolor{abstractbg}{rgb}{0.89804,0.94510,0.83137}
\begin{document}
\title{An Optical Coupling-Based Method for Catheter Shape Sensing Using Multicore Optical Fiber}
\author{Argyris N. Stassinakis and Panagiotis Vartholomeos
\thanks{\noindent
\begin{minipage}[c]{0.15\linewidth}
  \includegraphics[width=1.2cm]{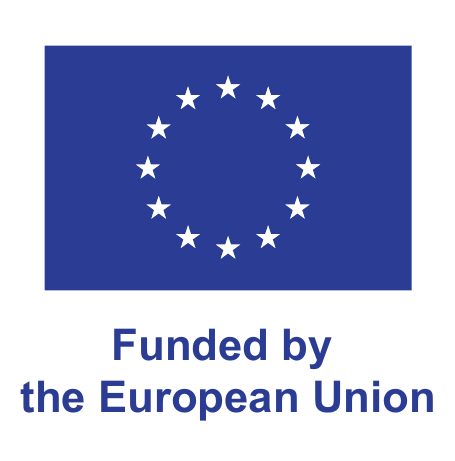}
\end{minipage}%
\vspace{0.02\linewidth}
\hspace{0.01\linewidth}%
\begin{minipage}[c]{0.80\linewidth}
  This work was funded by European Union under Horizon Europe (Grant No: 101099145 - project SoftReach, and Grant No 101136568 - project HERON).
\end{minipage}}
\thanks{A.N. Stassinakis, is with Department of Battle Systems, Naval Operations, Sea Studies, Navigation, Electronics and Telecommunications, Hellenic Naval Academy, Hadjikyriakou ave, 18539 Piraeus, Greece, and with the Department of Computer Science and Biomedical Informatics, University of Thessaly, Lamia, Papasiopoulou 2-4, 35100, Greece, (email: astassinakis@hna.gr)}
\thanks{P. Vartholomeos is with the School of Electrical and Computer Engineering, National Technical University of Athens, 9, Iroon Polytechniou str,
 157 72, Athens, Greece, and with the HERON - Hellenic Robotics Center of Excellence, Athena R.C., Aigialias 48 and Epidavrou, Marousi, 15125, Athens, Greece, (email: pvarthol@mail.ntua.gr)}}

\IEEEtitleabstractindextext{%
\fcolorbox{abstractbg}{abstractbg}{%
\begin{minipage}{\textwidth}%
\begin{abstract}
This work presents a bending estimation  method based on a multicore optical fiber for shape sensing applications. The proposed approach exploits bending-induced variations of the optical coupling between the central core and the surrounding outer cores of a multicore fiber. These coupling variations produce measurable optical power redistribution across the outer cores, enabling the estimation of both curvature and bending direction. A mathematical model is developed to relate the optical response of each core to the induced bending, enabling the extraction of curvature through a normalized parameter and known fiber geometry. An experimental setup was implemented to validate the proposed method under controlled bending conditions. Signal processing techniques were applied to the acquired data to compute the bending parameters and evaluate the system performance. The results demonstrate a consistent relationship between optical intensity changes and curvature, as well as reliable estimation of bending direction.  The proposed method provides a proof of concept for discrete segment-wise shape reconstruction, with potential applications in minimally invasive medical devices such as catheters and flexible endoscopes, where accurate and real-time shape reconstruction is critical.
\end{abstract}

\end{minipage}}}

\maketitle

\section{Introduction}
\label{sec:introduction}

\IEEEPARstart{M}{inimally} invasive procedures have enhanced modern invasive procedures by reducing patient trauma, recovery time, and procedural risk. Catheters are widely used in spinal and neurovascular interventions, where accurate knowledge of the device shape is essential for safe navigation through complex anatomical structures \cite{Wang2026SOWPT}, \cite{Filippi2025}, \cite{Yue2025} . While electromagnetic (EM) tracking systems can localize the catheter tip, they do not provide information about the full catheter shape, limiting navigation accuracy and interaction assessment with surrounding tissue \cite{McDougall2005},\cite{Chen2025}, \cite{Jackle2020}.

Fiber-optic sensing technologies, particularly fiber Bragg gratings (FBGs), have been extensively investigated for distributed shape sensing \cite{Presti2020}, \cite{Khan2019}, \cite{Gan2023}. Although FBG-based methods enable accurate strain measurements and shape reconstruction, they typically require wavelength interrogation systems, complex calibration, and increased hardware complexity.

Multicore optical fibers provide an attractive alternative by exploiting the different strain experienced by each core during bending. Because peripheral cores sit at fixed, known positions around the fiber's central axis, bending stretches cores on the outer side and compresses those on the inner side, with the strain magnitude scaling with each core's offset and the curvature itself. This creates a spatially varying optical response, whether in Bragg wavelength shift, modal phase, or inter-core coupling, that differs from core to core depending on bend orientation. Comparing responses across cores resolves both curvature magnitude and bending direction, something a single-core sensor cannot do on its own. This directional information is extracted from one fiber structure using standard interrogation methods, avoiding the need for multiple discrete fibers or complex multiplexed networks, and yielding a simpler, more compact sensing architecture. \cite{Force2023}--\cite{MCFBending2022}.

In this work, we propose a crosstalk-based bending estimation method using a multicore optical fiber for catheter shape sensing applications. A mathematical model relating optical intensity variations to curvature is developed, together with a signal processing method for simultaneous estimation of curvature and bending direction. The proposed method is experimentally validated under controlled bending conditions, demonstrating reliable performance while significantly reducing the complexity of the sensing system compared with conventional wavelength-based techniques. The remainder of this paper is organized as follows. Section II describes the sensing system and experimental setup. Section III presents the mathematical model. Section IV reports the experimental results. Section V discusses the findings and limitations. Finally, Section VI concludes the paper.

\section{System Description}

The proposed sensing system consists of a seven-core single-mode multicore optical fiber (IXF-MC-7-SM-1550), consisting of one central core surrounded by six outer cores in a symmetric hexagonal arrangement. A continuous-wave laser operating at 1550 nm is launched exclusively into the central core, while the six surrounding cores act as sensing channels. Under bending, the optical coupling (inter-core crosstalk) between the central core and each peripheral core changes according to the local deformation of the fiber.

The multicore fiber has a cladding diameter of approximately 125 µm, while the outer cores are uniformly positioned at a core-to-core spacing of approximately 35 µm. Their known angular positions, denoted by $\phi_i$ ($i=1,\ldots,6$), define the spatial sampling points used to estimate the bending direction.

When the fiber is bent, a non-uniform strain distribution develops across its cross-section, modifying the coupling conditions between the central core and the surrounding outer cores. Consequently, different amounts of optical power are coupled into each peripheral core depending on its angular position with respect to the bending plane. Measuring the optical power emerging from the six outer cores therefore provides a spatial distribution of the bending-induced inter-core crosstalk, which forms the basis for estimating both curvature and bending direction.

\begin{figure}[!t]
\centerline{\includegraphics[width=\columnwidth]{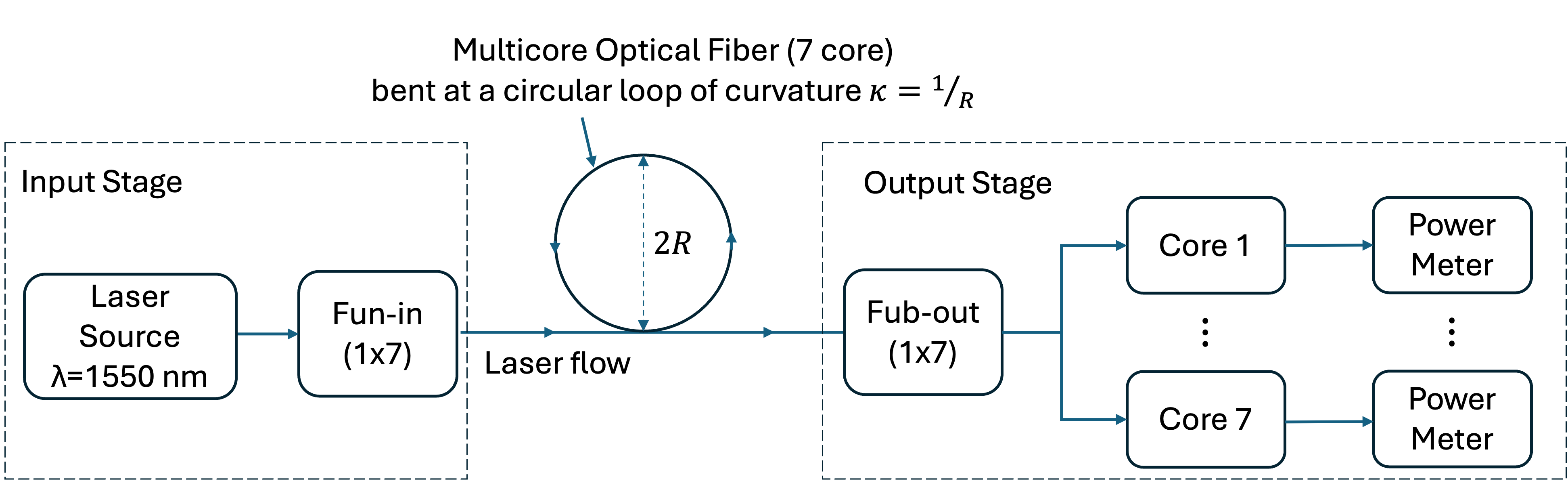}}
\caption{Block diagram of the system showing all subsystems of the proposed sensor.}
\label{fig1}
\end{figure}

The optical interrogation system is illustrated in
Fig.~\ref{fig1}. A continuous-wave laser operating at
$\lambda=1550~\mathrm{nm}$ with an optical power of $10~\mathrm{mW}$
is launched into the central core through a $1\times7$ fan-in device.
At the distal end, a corresponding fan-out separates the individual
core outputs. In the present proof-of-concept experiment, a single
optical power meter was sequentially connected to the six peripheral
fan-out channels. The central-core output was not required, since the
curvature and bending-direction estimators use only the optical powers
coupled into the six peripheral cores. For a future catheter implementation, the six peripheral outputs can be monitored simultaneously using a six-channel photodiode array.

\begin{figure}[!t]
\centerline{\includegraphics[width=\columnwidth]{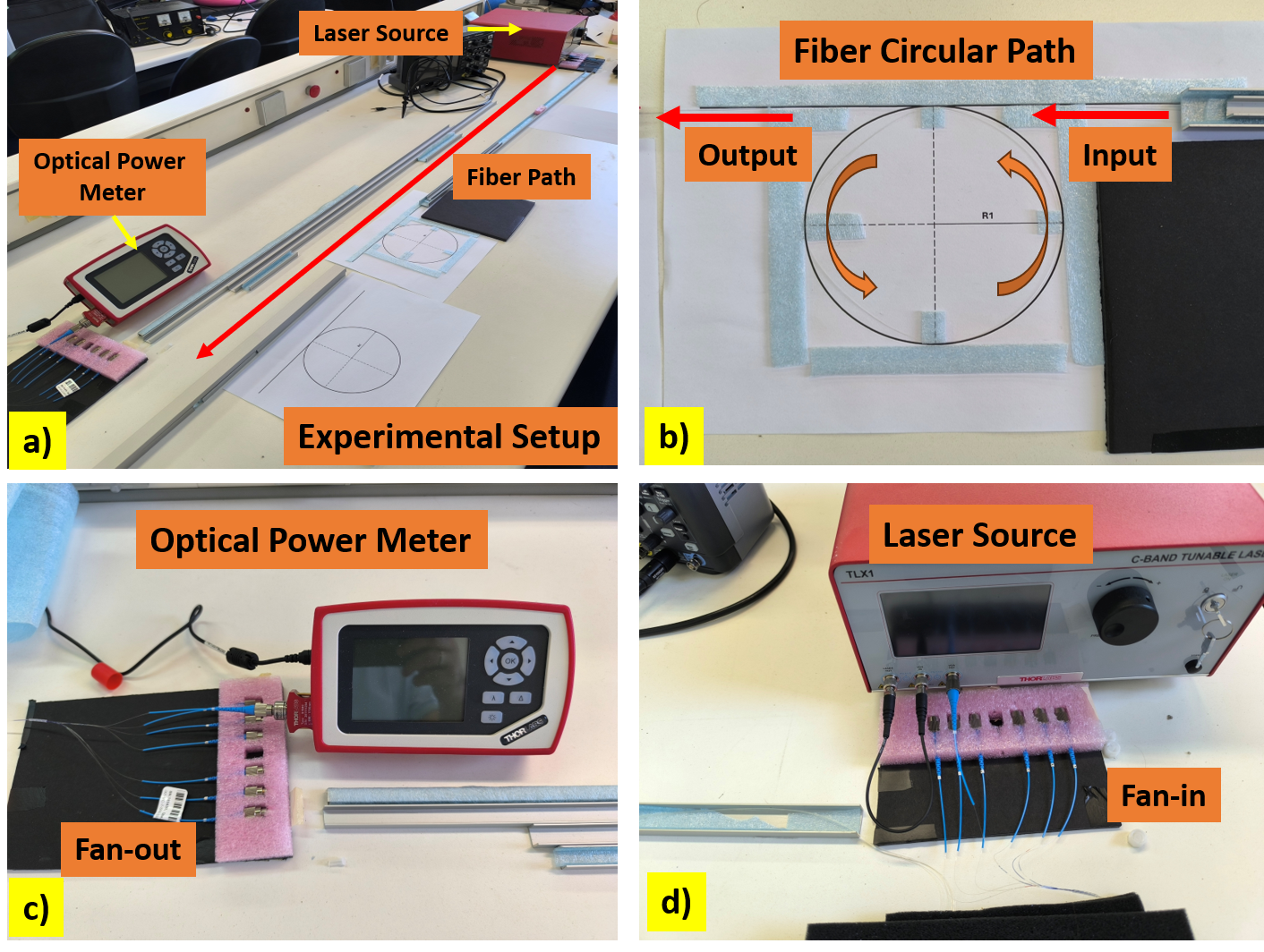}}
\caption{a) Total Experimental setup. b) Circular optical fiber path (c) Fan-out and optical power meter d) Laser source and fan-in.}
\label{fig2}
\end{figure}

For experimental validation, a custom planar fixture containing
printed circular trajectories of prescribed centerline radii was
designed at a known dimensional scale. For each bending condition, the
fiber was carefully positioned and stabilized along the corresponding
printed trajectory to ensure repeatable bending geometry and minimize
unintended mechanical variations. The reference curvature was
determined independently from the prescribed fixture geometry, rather
than from the optical measurements, and was calculated as
$\kappa_{\mathrm{ref}}=1/R$, where $R$ denotes the centerline radius of
the corresponding circular trajectory. The investigated radii ranged
from $71.4$ to $25.0~\mathrm{mm}$, corresponding to
$0.014\leq\kappa_{\mathrm{ref}}\leq0.040~\mathrm{mm}^{-1}$. The
experimental setup is shown in Fig.~\ref{fig2}.

For each bending configuration, a reference measurement was first acquired in the unbent state, followed by multiple optical power measurements from all seven cores to improve repeatability and reduce noise. The recorded data were then processed using the proposed methodology to estimate the curvature magnitude and bending direction.

\section{Mathematical Model}

\subsection{Bending-Induced Optical Response}
When the multicore optical fiber undergoes bending, a non-uniform strain distribution develops across its cross-section. This deformation modifies the optical coupling conditions between the central core and the surrounding outer cores, resulting in bending-dependent inter-core crosstalk. Consequently, the optical power coupled from the central core into each peripheral core varies according to its angular position relative to the bending plane.

Let $P_i$ denote the optical power measured at the $i$-th outer core, where $i=1,\ldots,N$. To compensate for differences in baseline inter-core crosstalk,
coupling efficiency, and detector response, the measured power of
each peripheral core is normalized with respect to its corresponding
unbent-state reference value. The relative optical power variation is
therefore defined as
\begin{equation}
\Delta P_i =
\frac{P_i-P_{i,0}}{P_{i,0}},
\label{eq:unbent_normalization}
\end{equation}
where $P_i$ is the power measured at the $i$th peripheral core under
bending and $P_{i,0}$ is the power measured at the same core in the
unbent state. Consequently, $\Delta P_i>0$ indicates an increase in
the crosstalk-induced optical power, whereas $\Delta P_i<0$ indicates
a decrease relative to the unbent condition. The quantity $\Delta P_i$
is dimensionless.

\subsection{Relation Between Strain and Curvature}

The proposed sensing model assumes that the multicore optical fiber undergoes pure bending within a single plane, referred to as the \emph{bending plane}. The orientation of this plane is described by the bending direction $\theta$, measured with respect to a fixed reference axis in the fiber cross-section. Likewise, the angular position of the $i$-th outer core is denoted by $\phi_i$, measured in the same reference frame.

\begin{figure}[!t]
\centerline{\includegraphics[width=\columnwidth]{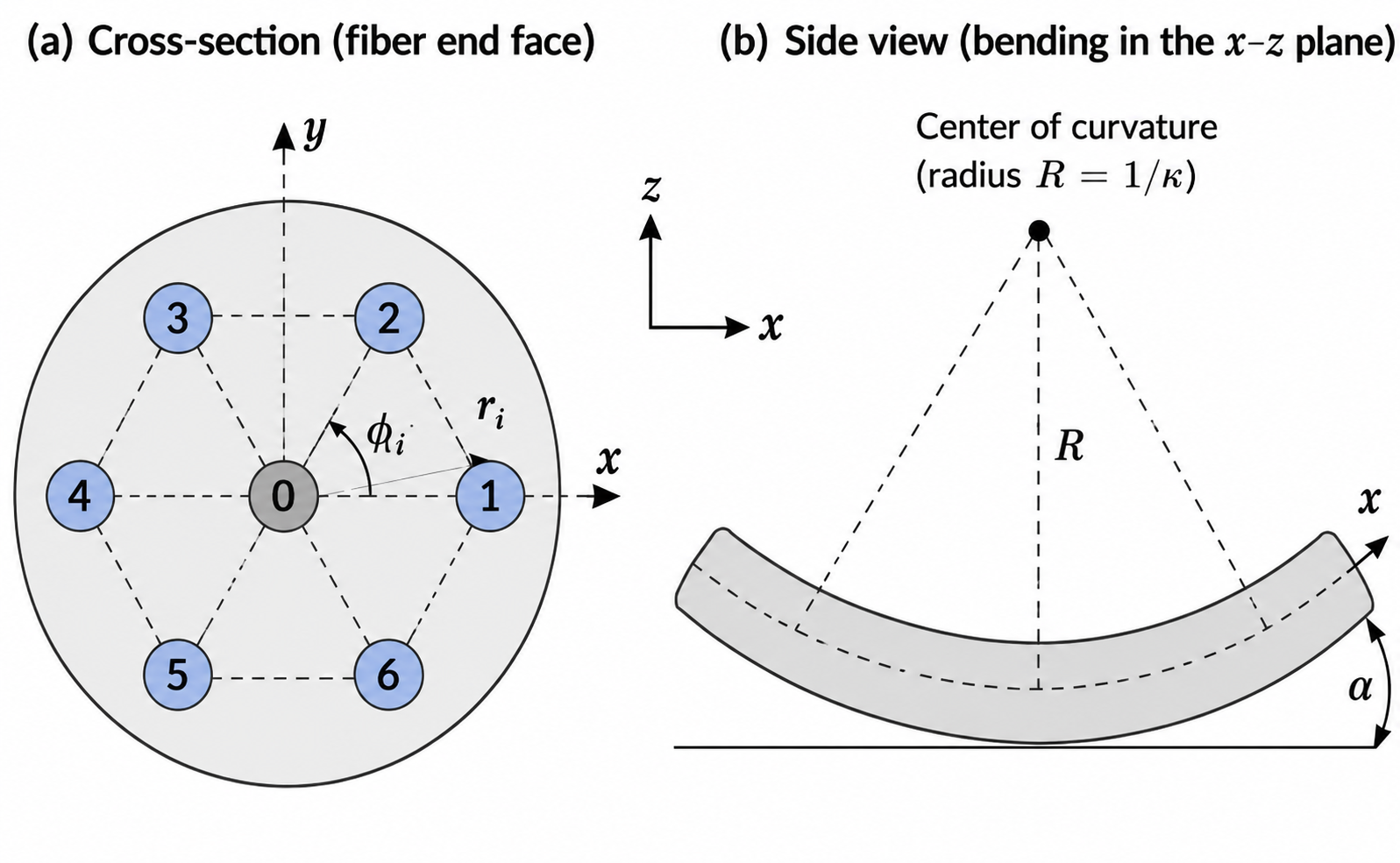}}
\caption{a) Radial Position of each core b) Bending direction}
\label{fig3}
\end{figure}

According to Euler--Bernoulli theory, the longitudinal strain produced by pure bending is proportional to the perpendicular distance from the neutral axis and is given by \cite{Gonzalez2024}, \cite{Modes2020}
\begin{equation}
\epsilon = \kappa y,
\end{equation}
where $\kappa$ is the curvature and $y$ is the signed distance from the neutral axis. Since the curvature is defined as \cite{Gonzalez2024}, \cite{Modes2020}
\begin{equation}
\kappa = \frac{1}{R},
\end{equation}
where $R$ is the bending radius, the strain increases linearly with the distance from the neutral axis. The geometry described above is depicted in Fig.~\ref{fig3}.

For the multicore fiber, the $i$-th core is located at a radial distance $r_i$ from the fiber center and at an angular position $\phi_i$. The perpendicular distance of the core from the neutral axis is therefore 

\begin{equation}
y_i = r_i \cos(\phi_i-\theta),
\end{equation}

where the angle $(\phi_i-\theta)$ represents the angular offset between the core position and the bending direction. Consequently, the longitudinal strain experienced by the $i$-th core can be expressed as

\begin{equation}
\epsilon_i = \kappa r_i \cos(\phi_i-\theta).
\label{eq:strain}
\end{equation}

where $r_i$ and $\phi_i$ define the radial position of the $i$-th core in polar coordinates, and $\theta$ represents the bending direction.
For a fiber segment of constant curvature $\kappa$ and arc length $L$, the local tangent orientation changes according to
\begin{equation}
\alpha=\kappa L,
\end{equation}
where $\alpha$ denotes the angular change of the tangent vector along the bent segment. It should be noted that $\alpha$ describes the geometrical evolution of the fiber centerline and should not be confused with the bending direction $\theta$ introduced in (\ref{eq:strain}), which defines the orientation of the bending plane in the fiber cross-section.

The bending-induced strain derived in \eqref{eq:strain}
modifies the phase-matching condition between the central core and each
peripheral core. Under the standard weak pairwise-coupling
approximation, coupled-mode theory (CMT) gives the power transferred
from the central core to the $i$th peripheral core after an interaction
length $L$ as \cite{Yariv1973}

\begin{equation}
P_i
\approx
P_{\mathrm{in}}
\frac{\mu_i^2}{\Omega_i^2}
\sin^2(\Omega_i L),
\qquad
\Omega_i
=
\sqrt{
\mu_i^2+
\left(\frac{\Delta\beta_i}{2}\right)^2
}
\label{eq:cmt}
\end{equation}

where $P_{\mathrm{in}}$ is the optical power launched into
the central core, $\mu_i$ is the coupling coefficient between the
central core and the $i$th peripheral core, and $\Delta\beta_i$ is
their propagation-constant mismatch. The right-hand side of
\eqref{eq:cmt} is hereafter denoted by
$F_i(\Delta\beta_i)$. Within the local perturbation model, $\mu_i$ and
$L$ are assumed to remain approximately constant for each bending
measurement.

Small manufacturing differences between the cores generally result in
a nonzero propagation-constant mismatch in the unbent state. Bending
perturbs this core-specific baseline according to

\begin{equation}
\Delta\beta_i
=
\Delta\beta_{i,0}
+
\delta\beta_i
\label{eq:baseline}
\end{equation}

where $\Delta\beta_{i,0}$ is the unbent mismatch and
$\delta\beta_i$ is the bend-induced perturbation. For small
longitudinal strain, the latter can be expressed to first order as

\begin{equation}
\begin{aligned}
\delta\beta_i
&=
g_i\epsilon_i
+
\mathcal{O}(\epsilon_i^2)
\\
&=
g_i\kappa r_i\cos(\phi_i-\theta)
+
\mathcal{O}\left[(\kappa r_i)^2\right]
\end{aligned}
\label{eq:dbeta}
\end{equation}

where $g_i$ is the core-specific strain-to-mismatch
coefficient and \eqref{eq:strain} has been used.

Although $F_i$ is even in $\Delta\beta_i$ about
$\Delta\beta_i=0$, the actual expansion is performed about the
generally nonzero unbent mismatch $\Delta\beta_{i,0}$. A first-order
Taylor expansion of the normalized response therefore gives
$\Delta P_i=
[F_i'(\Delta\beta_{i,0})/F_i(\Delta\beta_{i,0})]\delta\beta_i+
\mathcal{O}(\delta\beta_i^2)$. Combining this result with
\eqref{eq:dbeta} yields

\begin{equation}
\Delta P_i
\approx
S_i\kappa r_i\cos(\phi_i-\theta)
+
\mathcal{O}\left[(\kappa r_i)^2\right]
\label{eq:linearized}
\end{equation}

where
$S_i=g_iF_i'(\Delta\beta_{i,0})/
F_i(\Delta\beta_{i,0})$
is a core-specific first-order sensitivity coefficient.

Equation~\eqref{eq:linearized} is a local approximation requiring
$\kappa r_i\ll1$, negligible higher-order perturbation terms, weak
pairwise power transfer, stable interrogation conditions, and
approximately pure bending without significant twist. In the present
experiments, $\kappa_{\max}r=1.4\times10^{-3}$, corresponding to a
maximum outer-core strain of approximately $0.14\%$. Since the optical
perturbations were not independently characterized, no absolute
linearity boundary is claimed, and the conclusions are restricted to
$0.014$--$0.040~\mathrm{mm}^{-1}$.

Bending-dependent inter-core crosstalk has previously been described
using coupled-mode and coupled-power formulations. However, these formulations do not
imply a universally linear relationship between crosstalk and
curvature, since the response generally depends on the
propagation-constant mismatch, coupling coefficient, interaction
length, wavelength, and fiber geometry. In the present work, the
approximately linear local response is obtained by expanding the
coupled-mode power response about the nonzero, core-specific unbent
operating point and retaining only the first-order bending-induced
perturbation. This gives

\begin{equation}
\Delta P_i
\approx
S_i\kappa r_i\cos(\phi_i-\theta)
\label{eq:linearized}
\end{equation}

\noindent where $S_i$ is a core-specific sensitivity coefficient that
incorporates the unbent propagation-constant mismatch, coupling
coefficient, and interrogation parameters.
Equation~\eqref{eq:linearized} should therefore be interpreted as a
local first-order approximation rather than as a universal linear
crosstalk law. Its use in the present study is restricted to the
experimentally investigated curvature interval
$0.014$--$0.040~\mathrm{mm}^{-1}$, and no behavior outside this range
is inferred.

\subsection{Vector Formulation for Curvature Estimation}

To extract curvature and bending direction, two orthogonal components are defined:
\begin{equation}
A_x = \sum_{i=1}^{N} \Delta P_i \cos(\phi_i), \quad
A_y = \sum_{i=1}^{N} \Delta P_i \sin(\phi_i)
\end{equation}

Under symmetric core distribution and equal radial distances ($r_i = r$), these components are proportional to:

\begin{equation}
A_x \propto \kappa \cos\theta, \quad
A_y \propto \kappa \sin\theta
\end{equation}

Thus, the combined response magnitude is given by:

\begin{equation}
A = \sqrt{A_x^2 + A_y^2}
\label{eq:Harmonic_amplitude}
\end{equation}

which is proportional to the curvature $\kappa$.

\subsection{Normalization With Respect to the Effective Bending Length}

The first-harmonic amplitude depends not only on the local bending
condition but also on the effective length of the bent fiber segment.
To account for differences in the length over which the deformation is
applied, a second normalization is introduced:
\begin{equation}
A_L =
\frac{A}{L}
=
\frac{\sqrt{A_x^2+A_y^2}}{L},
\label{eq:length_normalization}
\end{equation}
where $L$ is the effective bending length and $A_L$ is the
length-normalized harmonic amplitude.The quantity $A_L$ is introduced here as an empirical first-order
normalization and is not claimed to be a standard or universal
parameter of multicore-fiber sensors. In particular, division by $L$
is not treated as an exact consequence of coupled-mode theory over an
unrestricted interaction-length range. Instead, it compensates
empirically for the variation in effective bending length within the
investigated experimental conditions.This normalization is distinct
from the core-specific unbent-reference normalization introduced in
\eqref{eq:unbent_normalization}. The first normalization is applied to
the individual core powers, whereas the second is applied to the
extracted global harmonic amplitude.

In the present experimental setup, $L$ corresponds to the
mechanically constrained fiber length forming the circular bend. The
quantity $A_L$ is used as the curvature-sensitive feature, while the
curvature is obtained through an experimentally determined calibration
relationship,
\begin{equation}
\hat{\kappa}=f(A_L).
\label{eq:curvature_calibration}
\end{equation}
Thus, $A_L$ is not assumed to be numerically identical to the
curvature. Instead, the relationship between the two quantities is
established through calibration. The bending direction is obtained from the orthogonal response components as

\begin{equation}
\theta = \tan^{-1} \left( \frac{A_y}{A_x} \right)
\label{eq:Direction}
\end{equation}

allowing simultaneous estimation of both curvature magnitude and bending direction from the measured optical power variations.

\section{Results}

This section presents the experimental results obtained using the proposed crosstalk-based bending estimation method. The relationship between the bending-induced inter-core crosstalk response and curvature, as well as the accuracy of the bending direction estimation, are evaluated.

The variation of the normalized crosstalk-induced optical power, $\Delta Pi$, measured at each peripheral core as a function of the imposed curvature is first examined.
First, the optical powers resulting from bending-induced inter-core crosstalk are normalized with respect to the unbent reference state, resulting in the quantities $\Delta Pi$. This step compensates for differences in optical coupling efficiency, detector response, and baseline crosstalk levels, allowing consistent comparison between measurements.

The normalized optical power variations are then combined through the harmonic formulation to obtain the global response amplitude $A$. However, since $A$ still depends on the extent of the bent fiber segment, a second normalization step is introduced with respect to the effective bending length $L$. The resulting quantity $A/L$ represents the normalized bending response and is directly related to the intrinsic curvature of the fiber.

\begin{figure}[!t]
\centerline{\includegraphics[width=\columnwidth]{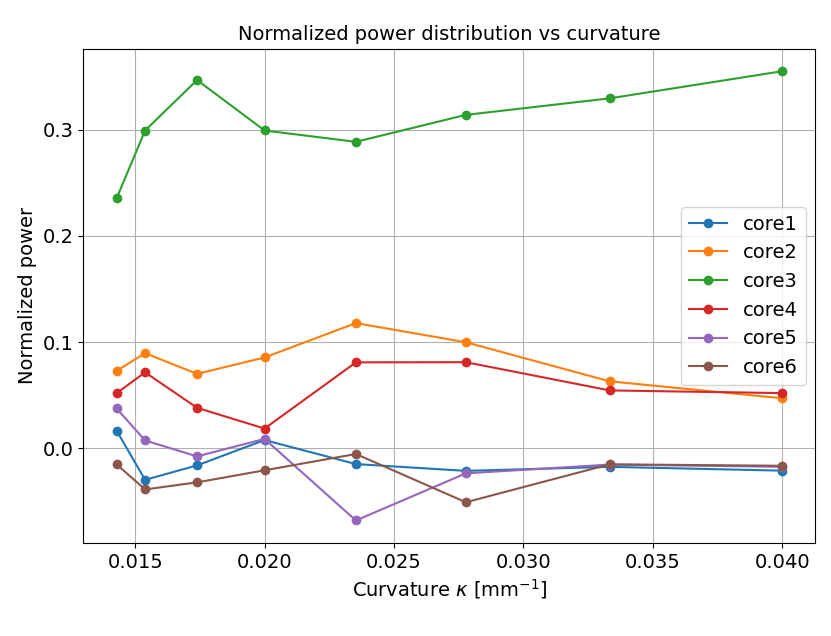}}
\caption{Normalized crosstalk-induced optical power variation.}
\label{fig4}
\end{figure}

As shown in Fig.~\ref{fig4}, each peripheral core exhibits a distinct crosstalk response depending on its angular position relative to the bending direction. Cores located closer to the outer side of the bend receive stronger coupled optical power, while those located toward the inner side exhibit reduced coupling. This behavior is consistent with the bending-induced inter-core coupling model.

To further validate the proposed model, the normalized optical responses of the multicore fiber are analyzed as a function of the core angular position. For each bending configuration, the measured signals are fitted using a sinusoidal model.

\begin{figure}[!t]
\centerline{\includegraphics[width=\columnwidth]{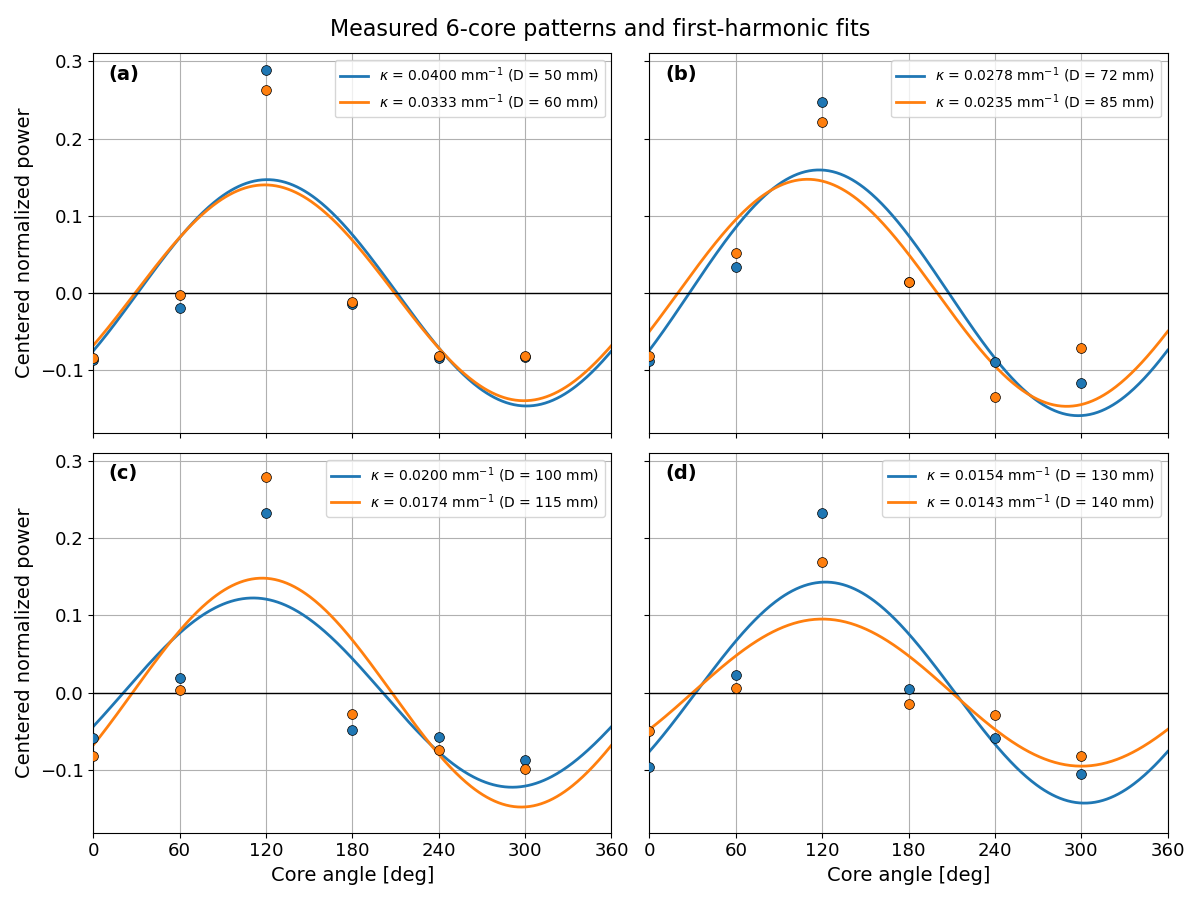}}
\caption{Measured normalized cross talk responses across the six cores and corresponding first-harmonic fits for different curvature values.}
\label{fig6}
\end{figure}

Fig.~\ref{fig6} shows the measured optical power distribution across the cores as a function of their angular position, along with the corresponding harmonic fits. The sinusoidal model captures the general trend of the measured data, reflecting the expected cosine dependence of the strain distribution under bending.

Despite the limited number of sensing points (six cores), the harmonic fitting provides a reasonable approximation of the underlying continuous response. Small discrepancies between the measured points and the fitted curves can be attributed to experimental noise, non-ideal bending conditions, and variations in core sensitivity.

The amplitude of the fitted harmonic corresponds to the parameter $A$, which is used as a key feature for curvature estimation in the subsequent analysis. This result confirms that the sinusoidal representation is sufficient to capture the essential characteristics of the bending-induced optical response.

The relationship between the extracted harmonic amplitude of the crosstalk response and the imposed curvature is investigated in order to validate the proposed sensing model.

\begin{figure}[!t]
\centerline{\includegraphics[width=\columnwidth]{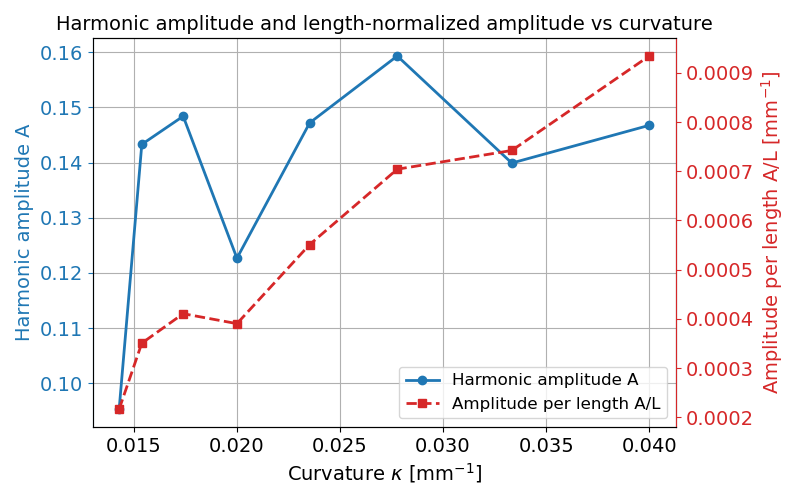}}
\caption{Harmonic amplitude $A$ and Length-normalized amplitude $A/L$ as a function of curvature $\kappa$.}
\label{fig7}
\end{figure}

As shown in Fig.~\ref{fig7}, the harmonic amplitude $A$ exhibits a generally increasing trend with respect to curvature, which is consistent with the theoretical model. The combined response of the multicore fiber is expected to scale with the bending intensity, leading to higher values of $A$ for increased curvature.

However, small fluctuations and deviations from strict monotonic behavior are observed. These variations are primarily attributed to the experimental procedure, where different curvature values are achieved by forming circular arcs with varying radii. As a result, the effective length and geometric configuration of the bent fiber segment change slightly between measurements.

These changes affect the optical coupling conditions and loss mechanisms within the fiber, leading to variations in the measured optical power and, consequently, in the extracted amplitude $A$. Therefore, the observed non-uniformities are expected and do not contradict the underlying model.

To address the variations observed in the harmonic amplitude $A$, a normalization with respect to the effective bending length $L$ is applied. As discussed in Section III, this step is necessary to decouple the effect of bending intensity from the influence of the length over which the deformation is imposed. 

Also, Fig.~\ref{fig7} presents the normalized amplitude $A/L$ as a function of curvature. Compared to the unnormalized case, a significantly more consistent and monotonic relationship is observed. The normalized quantity therefore represents the effective magnitude of the bending-induced crosstalk response, making it a robust feature for curvature estimation.

The resulting curve exhibits a clearer trend with reduced fluctuations, indicating that the normalization effectively stabilizes the response across different bending configurations. This behavior supports the validity of the proposed model and highlights the importance of incorporating length normalization for accurate curvature estimation.

To quantify the relationship between the normalized amplitude and curvature, a regression analysis was performed. The normalized parameter $A/L$ exhibited a strong correlation with curvature, yielding a Pearson correlation coefficient of $r = 0.968$. Furthermore, the quadratic fitting model achieved a coefficient of determination of $R^2 = 0.952$, confirming the effectiveness of the normalization approach and the suitability of $A/L$ as a reliable curvature estimation metric.

Overall, the normalized parameter $A/L$ provides a more reliable and physically meaningful metric, enabling improved correlation with curvature and forming a robust basis for subsequent estimation steps.

The performance of the proposed method in estimating the bending direction is evaluated by examining the estimated angle $\theta$ as a function of the imposed curvature.

\begin{figure}[!t]
\centerline{\includegraphics[width=\columnwidth]{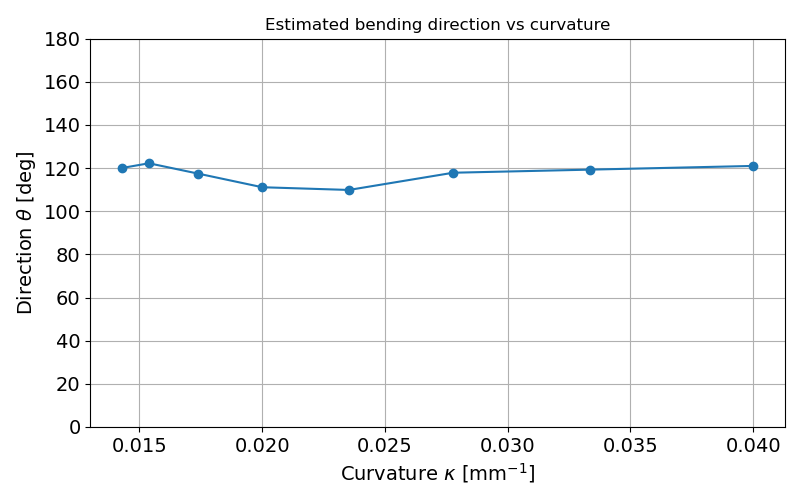}}
\caption{ Stability of the estimated bending direction $\theta$ with
varying curvature $\kappa$ at a fixed imposed bending orientation.}
\label{fig9}
\end{figure}

As shown in Fig.~\ref{fig9}, the estimated bending direction remains within a relatively narrow range across different curvature values. This indicates that the proposed method is capable of consistently capturing the orientation of the applied bending. Ideally, the bending direction should remain constant, since the fiber is bent within the same plane throughout the experiment. The observed variations in $\theta$ can be attributed to experimental factors such as slight misalignment of the fiber, non-ideal circular bending, and sensitivity differences between the cores. Additionally, noise in the optical measurements and small deviations in the positioning of the fiber may contribute to fluctuations in the estimated angle. Despite these variations, the overall stability of the estimated direction demonstrates the robustness of the vector-based formulation using $A_x$ and $A_y$. The results confirm that the method can reliably extract bending orientation, even in the presence of experimental imperfections. This capability is particularly important for applications in catheter-based systems, where accurate knowledge of both curvature and direction is required for effective shape reconstruction. To establish a direct relationship between the measured optical response and curvature, a calibration process is performed using the normalized amplitude $A/L$.

\begin{figure}[!t]
\centerline{\includegraphics[width=\columnwidth]{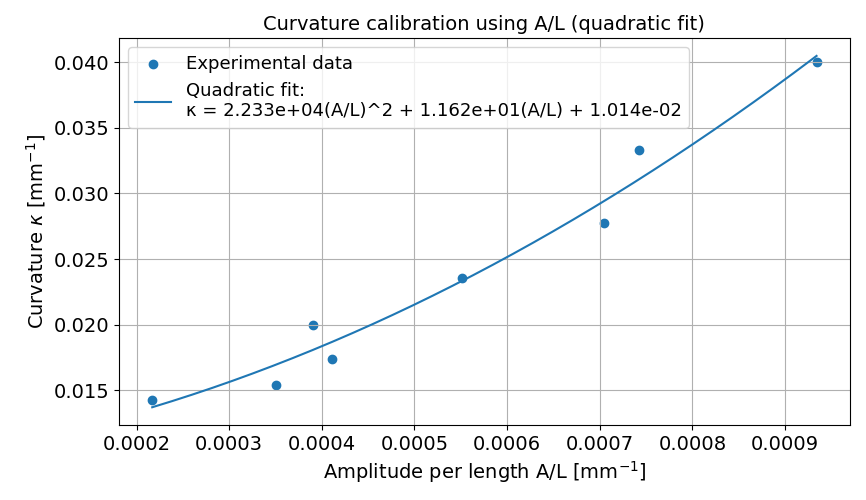}}
\caption{Curvature calibration using the normalized amplitude $A/L$ with quadratic fitting.}
\label{fig10}
\end{figure}

Fig.~\ref{fig10} shows the relationship between the normalized amplitude $A/L$ and the corresponding curvature values. A clear monotonic trend is observed, indicating that $A/L$ can be effectively used as a predictor of curvature.

To model this relationship, a quadratic fit is applied to the experimental data. The fitted curve captures the nonlinear behavior observed in the measurements and provides an accurate approximation of the underlying mapping between $A/L$ and $\kappa$.

The use of a quadratic model reflects the fact that the relationship between optical intensity variations and curvature is not strictly linear, due to factors such as non-uniform strain distribution, optical coupling effects, and system nonlinearities.

This calibration enables the inverse estimation of curvature from measured signals, forming the basis for real-time sensing applications. Given a measured value of $A/L$, the corresponding curvature can be directly obtained using the fitted model.

Overall, the results demonstrate that the proposed method supports a reliable and practical calibration strategy, allowing the system to be used as a quantitative bending sensor.

\subsection{Repeatability Analysis}

To evaluate the repeatability of the proposed sensing method, the experimental procedure was repeated multiple times for each bending configuration. For each imposed curvature, the multicore fiber was reshaped into the corresponding circular arc and the optical power signals from all cores were recorded. For each trial, the normalized optical responses were computed and the feature parameters $A$, $A/L$, and $\theta$ were extracted. The mean value and standard deviation were then calculated across repeated measurements for each curvature level.

\begin{table}
\caption{Repeatability analysis of the normalized amplitude $A/L$.}
\label{tab:repeatability_AL}
\setlength{\tabcolsep}{3pt}
\centering
\begin{tabular}{|p{70pt}|p{70pt}|p{70pt}|}
\hline
Curvature $\kappa$ &
Mean $A/L$ &
Std. dev. \\
\hline
0.014 & $22\cdot 10^{-5}$ & $8\cdot 10^{-6}$ \\
0.015 & $35\cdot 10^{-5}$ & $11\cdot 10^{-6}$ \\
0.017 & $41\cdot 10^{-5}$ & $12\cdot 10^{-6}$ \\
0.020 & $39\cdot 10^{-5}$ & $14\cdot 10^{-6}$ \\
0.023 & $55\cdot 10^{-5}$ & $16\cdot 10^{-6}$ \\
0.028 & $71\cdot 10^{-5}$ & $18\cdot 10^{-6}$ \\
0.033 & $74\cdot 10^{-5}$ & $22\cdot 10^{-6}$ \\
0.040 & $93\cdot 10^{-5}$ & $26\cdot 10^{-6}$ \\
\hline
\end{tabular}
\end{table}

Table~\ref{tab:repeatability_AL} summarizes the repeatability of the normalized amplitude for each curvature level. The low standard deviation values indicate that the extracted feature remains stable across repeated trials, confirming that the proposed processing method provides consistent measurements.

\begin{table}
\caption{Repeatability analysis of bending direction estimation.}
\label{tab:repeatability_theta}
\setlength{\tabcolsep}{3pt}
\centering
\begin{tabular}{|p{70pt}|p{70pt}|p{70pt}|}
\hline
Curvature $\kappa$ &
Mean $\theta$ (deg) &
Std. dev. (deg) \\
\hline
0.014 & 119.8 & 1.5 \\
0.015 & 121.2 & 1.8 \\
0.017 & 117.5 & 2.1 \\
0.020 & 111.2 & 2.5 \\
0.023 & 110.5 & 2.7 \\
0.028 & 117.9 & 1.9 \\
0.033 & 119.1 & 1.6 \\
0.040 & 120.7 & 1.4 \\
\hline
\end{tabular}
\end{table}

Table~\ref{tab:repeatability_theta} presents the repeatability of the bending direction estimation. Since the bending was applied within the same plane throughout the experiments, the estimated direction is expected to remain approximately constant. Small variations in $\theta$ are attributed to minor fiber repositioning, alignment errors, and measurement noise. Overall, the repeatability analysis confirms that both the normalized amplitude and the estimated bending direction remain consistent across repeated measurements. This supports the reliability of the proposed intensity-based sensing approach and its suitability for inverse curvature estimation.

\subsection{  Sequential Segment-Wise Fiber Path Reconstruction and
Validation}
\label{subsec:3d_reconstruction}
For the experimental validation of the 3-dimensional  reconstruction, the multicore fiber was guided along a predefined trajectory with known local curvature. The reference path was formed within a custom-designed foam fixture, which provided compliant and uniform mechanical support along the fiber length. The use of foam minimized localized or asymmetric contact forces that could perturb the inter-core coupling response, while maintaining the fiber in the prescribed geometry throughout the measurements. The sensing
fiber was divided into $N_s$ spatially indexed segments of equal
length $\Delta s$. During acquisition step $n$, only the segment
starting at $s_n=n\Delta s$ was placed in the bending fixture, while
the remaining fiber was maintained in a fixed straight configuration.
A common angular reference was preserved throughout the experiment to
avoid rotation of the fiber cross-section between successive
measurements.

For each segment, the corresponding unbent and bent optical power
vectors were recorded. The core responses were normalized with
respect to their segment-specific unbent values according to
\eqref{eq:unbent_normalization}. The harmonic amplitude, bending
direction, length-normalized amplitude, and curvature were then
obtained using
\eqref{eq:Harmonic_amplitude},
\eqref{eq:Direction},
\eqref{eq:length_normalization}, and
\eqref{eq:curvature_calibration}, respectively. The resulting bending
parameters were stored together with the known spatial coordinate of
the segment as the ordered sequence
\begin{equation}
\mathcal{Q}
=
\left\{
(s_n,\hat{\kappa}_n,\hat{\theta}_n)
\right\}_{n=0}^{N_s-1}.
\label{eq:segment_sequence}
\end{equation}
After each measurement, the fiber was calibrated to the unbent
condition. In this way, the estimated curvature
and bending direction remained associated with the corresponding
arc-length interval $[s_n,s_n+\Delta s)$.

The reconstruction assumes piecewise-constant curvature and bending
direction within each segment. Starting from a known initial position
and orientation, the local tangent and material frame were updated
using the estimated pair
$(\hat{\kappa}_n,\hat{\theta}_n)$, and the centerline position was
propagated according to
\begin{equation}
\mathbf{r}_{n+1}
=
\mathbf{r}_n+\Delta s\,\mathbf{t}_n,
\label{eq:centerline_update}
\end{equation}
where $\mathbf{t}_n$ is the local tangent vector obtained from the
constant-curvature frame update. Repeating this procedure for the
ordered segment sequence reconstructs the complete fiber path. 

The present experiment employs sequential segment-wise acquisition:
the local bending parameters are measured independently for each
$\Delta s$ segment and subsequently combined for shape
reconstruction. Therefore, it validates the segment indexing and
reconstruction methodology, while simultaneous distributed
interrogation of all segments would require an additional spatially
resolved or multiplexed interrogation mechanism.

\begin{figure}[!t]
\centerline{\includegraphics[width=\columnwidth]{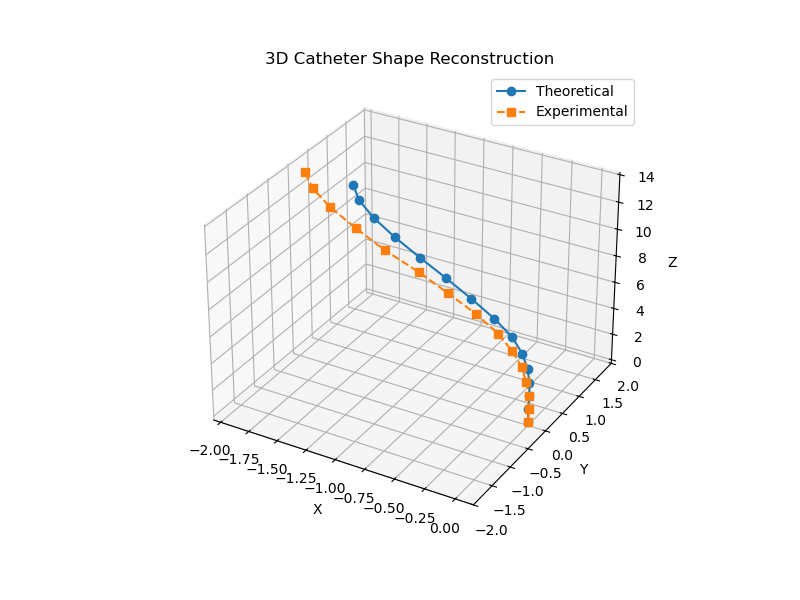}}
\caption{X--Z projection of the theoretical and experimentally reconstructed fiber trajectories.}
\label{fig:3D_reconstruction}
\end{figure}

Fig.~\ref{fig:3D_reconstruction} presents the reconstructed three-dimensional trajectory together with the theoretical reference geometry. A good overall agreement is observed between the two curves, indicating that the proposed sensing approach successfully captures the global deformation behavior of the fiber. Small deviations between the trajectories can be attributed to measurement noise, optical coupling variations, curvature estimation errors, and discretization effects introduced during the reconstruction process.

\begin{figure}[!t]
\centerline{\includegraphics[width=\columnwidth]{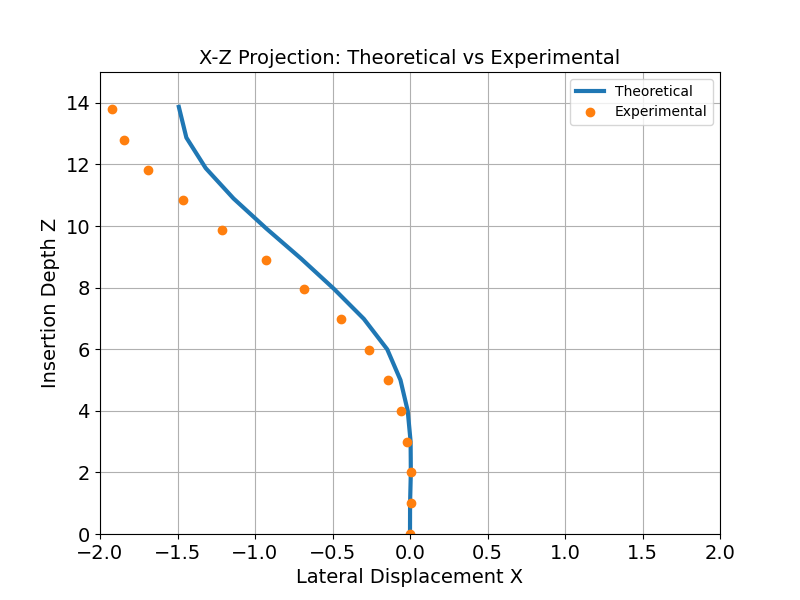}}
\caption{X--Z projection of the theoretical and experimentally reconstructed fiber trajectories.}
\label{fig:fig11}
\end{figure}

Fig.~\ref{fig:fig11}, which is the X--Z projection of Fig.~\ref{fig:3D_reconstruction}, demonstrates that the experimentally reconstructed points closely follow the theoretical trajectory throughout the insertion depth. The agreement between the two curves confirms the validity of the curvature estimation framework and the effectiveness of the proposed reconstruction methodology. Although small discrepancies become visible at larger insertion depths, the overall geometric trend is accurately reproduced.

To quantify the accuracy of the proposed method, the estimated
curvature and bending direction were compared with their corresponding
reference values. Curvature accuracy was evaluated using the mean
absolute error (MAE), root-mean-square error (RMSE), and maximum
absolute error. The reconstruction accuracy was additionally characterized by the
centerline RMSE and the tip-position error relative to the prescribed
reference trajectory. The resulting performance metrics are summarized
in Table~\ref{tab:accuracy_metrics}.

\begin{table}
\caption{Quantitative accuracy metrics of the proposed sensing and
reconstruction method.}
\label{tab:accuracy_metrics}
\setlength{\tabcolsep}{3pt}
\centering
\begin{tabular}{|p{112pt}|p{52pt}|p{52pt}|}
\hline
Performance metric & Value & Unit \\
\hline
Curvature MAE
& 0.0016
& $\mathrm{mm}^{-1}$ \\
\hline
Curvature RMSE
& 0.0018
& $\mathrm{mm}^{-1}$ \\
\hline
Direction circular MAE
& 3.5
& deg \\
\hline
Direction circular RMSE
& 4.8
& deg \\
\hline
Tip-position error
& 0.56
& mm \\
\hline
\end{tabular}
\end{table}

\added{
The results demonstrate that the proposed method achieved a curvature MAE of XX~$\mathrm{mm}^{-1}$ and a circular direction MAE of XX$^{\circ}$ over the investigated validation conditions. The reconstructed centerline exhibited an RMSE of XX~mm, while the corresponding tip-position error was XX~mm. These results complement the repeatability analysis by quantifying the agreement with the independently prescribed reference conditions. }

The obtained results demonstrate that the proposed multicore fiber sensing framework is capable of recovering not only local curvature information but also the global spatial trajectory of the fiber. This capability is particularly relevant for catheter-based applications, where real-time knowledge of the device shape can significantly improve navigation accuracy and procedural safety. The presented reconstruction therefore provides a proof-of-concept validation of the proposed approach and represents an important step toward full catheter shape sensing and navigation.

\section{Discussion}

The experimental results validate the proposed crosstalk-based multicore fiber sensing approach for simultaneous curvature and bending direction estimation.

Normalizing the harmonic amplitude by the effective bending length significantly improves the consistency of the estimated response, yielding a stronger and more monotonic correlation with curvature. This confirms that the proposed normalization effectively compensates for variations associated with different bending lengths and optical coupling conditions.

The vector-based formulation further enables reliable estimation of the bending direction, which remained stable throughout the experiments despite minor alignment errors and measurement noise. In addition, the low variability observed in the repeatability analysis demonstrates the robustness of the proposed sensing and signal processing methodology.

The main limitation of the current study is that the experiments were conducted under controlled bending conditions and assume uniform core characteristics and an approximately linear optical response. Future work will focus on validating the method under more realistic catheter deformations and reducing errors in 3 dimensional reconstruction.

Overall, the proposed approach provides a simple, low-complexity, and cost-effective solution for multicore fiber bending sensing, making it a promising candidate for real-time catheter shape sensing and navigation.

Representative multicore-fiber bending sensors have demonstrated high
performance using wavelength-resolved interrogation. Villatoro
\textit{et al.} reported a sensitivity of $4094~\mathrm{pm/deg}$
using an asymmetric three-core interferometric structure
\cite{Villatoro2016}, while Arrizabalaga \textit{et al.} reported
curvature sensitivities of $15.9$ and $-17.5~\mathrm{nm/m^{-1}}$
using a laser-modified asymmetric seven-core fiber
\cite{Arrizabalaga2020}. Omnidirectional sensing over $360^{\circ}$
has also been demonstrated by combining wavelength-shift and optical-
power measurements using a broadband source, spectrometer, and
photodetector \cite{Amorebieta2021}. Although these sensitivities are
not directly comparable with the normalized intensity feature used
here, the present proof-of-concept offers reduced spectral-
interrogation complexity by employing an unmodified multicore fiber,
a continuous-wave source, and optical-power measurements. This
simplicity is obtained at the expense of empirical calibration, while
complete multi-angle validation remains necessary in future work.

\section{Conclusions}

This work presented a crosstalk-based bending estimation method using a seven-core multicore optical fiber. By exploiting bending-induced variations in the optical coupling between the central core and the surrounding outer cores, both curvature and bending direction were successfully estimated through a simple signal processing framework. The experimental results confirmed a clear relationship between the measured signals and curvature. The use of harmonic representation enabled effective feature extraction, while normalization with respect to the bending length improved consistency and robustness. The vector-based formulation further allowed reliable direction estimation. A key outcome is the establishment of a calibration model that enables inverse estimation of curvature from optical measurements, supporting practical sensing applications. The proposed approach offers a low-complexity and cost-effective alternative to conventional techniques, making it suitable for integration into catheter-based systems. The present sequential segment-wise reconstruction provides a proof-of-concept validation of the proposed methodology. Future work will focus on integrating a spatially resolved interrogation mechanism
for simultaneous distributed shape sensing and on validating the system under realistic catheter deformations.

\begin{IEEEbiography}[{\includegraphics[width=1in,height=1.25in,clip,keepaspectratio]{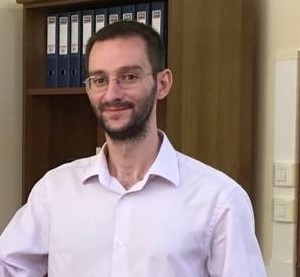}}]{Argyris N. Stassinakis} received the B.Sc. degree in Physics, the M.Sc. degree in Radioelectronics and Electronics, and the Ph.D. degree in Physics from the Department of Physics, National and Kapodistrian University of Athens, Athens, Greece. His doctoral research focused on wireless optical communications. He is currently an Assistant Professor with the Hellenic Naval Academy, Piraeus, Greece. His research interests include optical fiber sensing, wireless optical communications, optical instrumentation, and photonic sensing systems.
\end{IEEEbiography}
\vspace{-1.5em}
\begin{IEEEbiography}[{\includegraphics[width=1in,height=1.25in,clip,keepaspectratio]{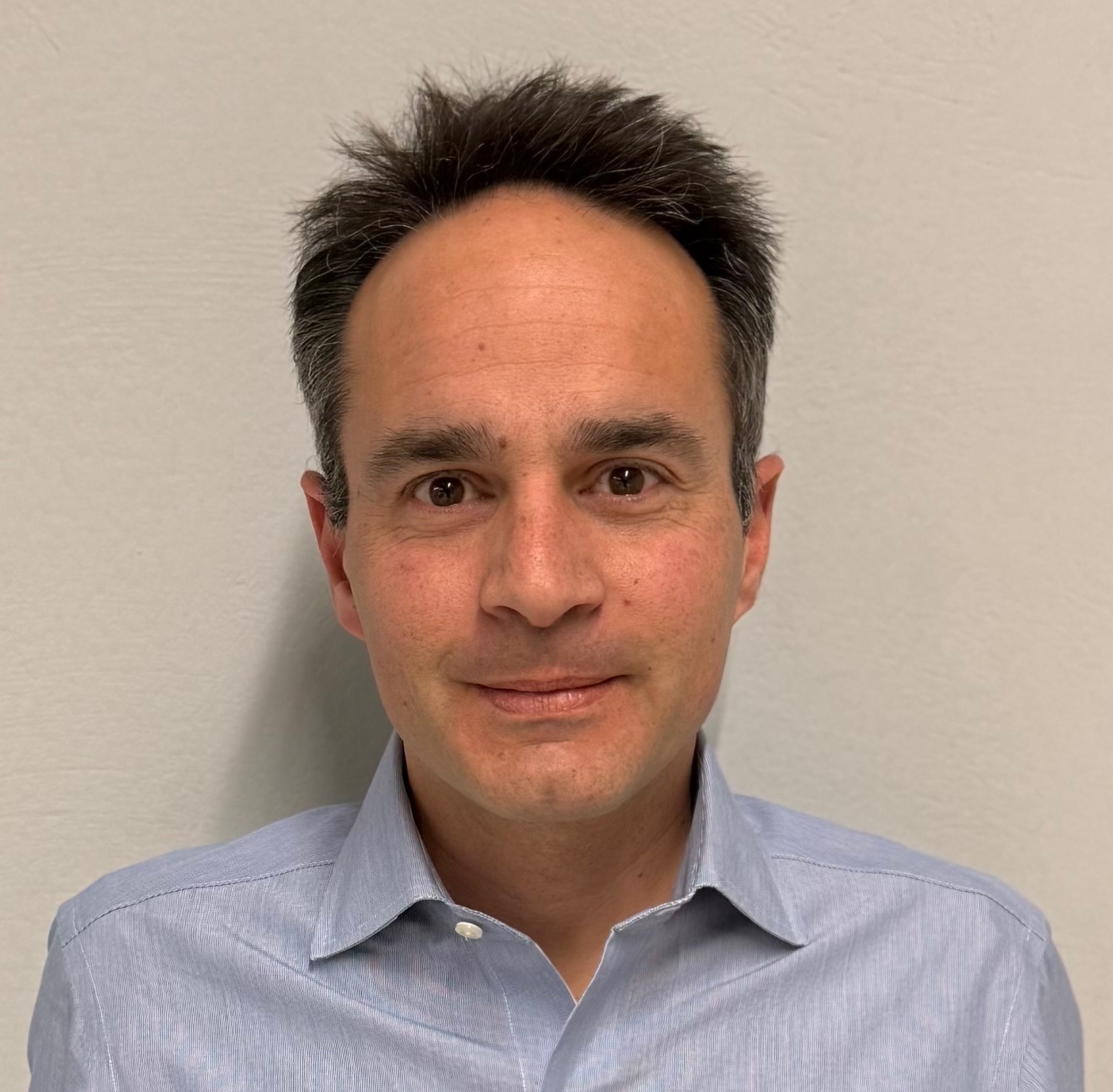}}]{Panagiotis Vartholomeos} received his MEng degree in Electrical and Electronic Engineering from Imperial College London  and his PhD in Robotics from the School of Mechanical Engineering at the National Technical University of Athens (NTUA). He conducted postdoctoral research in surgical robotics as a Harvard Research Fellow at Harvard University and its affiliated teaching hospitals—Boston Children’s Hospital and Brigham and Women’s Hospital. Since December 2025, he has been serving as Assistant Professor at the School of Electrical and Computer Engineering at NTUA. Previously, from June 2021 to December 2025, he served as Assistant Professor in the Department of Computer Science and Biomedical Informatics at the University of Thessaly. 
\end{IEEEbiography}

\end{document}